\PassOptionsToPackage{a4paper}{geometry}
\documentclass{ws-ijgmmp}

\usepackage[english]{babel}
\usepackage[T1]{fontenc}
\usepackage{lmodern}
\usepackage{microtype}

\usepackage{amsmath,amssymb,amsfonts,
mathtools}
\usepackage{bm}
\usepackage{graphicx}
\usepackage{tikz}
\usepackage{enumitem}
\usepackage{float}
\usepackage{epigraph}
\usepackage{braket}
\usepackage{geometry}
\usepackage[colorlinks=true,
            linkcolor=purple,
            citecolor=purple,
            urlcolor=purple]{hyperref}

\newtheorem{observation}[theorem]{Observation}

\title{
    \vspace{-1cm}
    {\Large\bfseries Fisher Information, the Quantum Geometric Tensor, and the Geometry of Pure States} 
}

\author{
    {\normalsize Vanessa Lenzotti, Department of Physics, ETH Zurich, Switzerland.}\\
    {\normalsize Rita Fioresi, FaBiT, University of Bologna, Italy.}
    }

\date{}

\begin{document}

\maketitle

\vspace{0.5cm}

\begin{abstract}
This paper offers a quick introduction to the geometry underlying quantum
information. We begin with the classical Fisher information matrix and
its role in parameter estimation, then explain how quantum measurements
lead to the quantum Fisher information and the quantum
Cramér--Rao bound. We next study the quantum geometric tensor for
families of pure states, showing how its real part defines the quantum
metric while its imaginary part is related to the Berry curvature.
These ideas are illustrated by a spin-\(\tfrac12\) particle in a
magnetic field. Finally, we discuss the relation between the quantum
geometric tensor, the Fubini--Study metric, and Kähler geometry.
Our aim is to provide a self-contained account that connects the
mathematical structures of quantum information geometry with their
physical meaning in measurement and state distinguishability.
\end{abstract}

\vspace{0.3cm}

\vspace{0.3cm}

\bigskip



\section*{Introduction}
\hspace*{1.5em} Quantum information geometry has attracted increasing attention as a
framework for studying the geometry of quantum states and the
information they encode. Its connections with
quantum sensing, condensed matter physics and aspects of quantum computing have motivated a
growing body of work; introductory accounts of the subject and some
of its applications can be found in \cite{ercolessi, lambert, witten}.

\medskip
One natural starting point is the Fisher information matrix, a
well-established tool in classical statistics and parameter
estimation \cite{amari, martens}. In classical
information geometry, the Fisher information matrix equips a
parametrized statistical model with a natural Riemannian metric. This becomes
especially useful in machine learning contexts \cite{fz, sommers}. In
quantum theory, measurement outcomes are probabilistic too, but their
probability distributions depend on the measurement performed \cite{nielsen}. This
leads to a natural question regarding how we can
quantify the information about
a parameter that is available in a quantum state, independently of a
particular measurement.

This key question connects quantum estimation theory with the geometry of
quantum states. For a parameter-dependent quantum state, each
measurement induces a classical statistical model and hence a Fisher
information. Optimizing over measurements leads to the quantum Fisher
information and to the quantum Cramér--Rao bound, which limits the
precision with which the parameter can be estimated \cite{paris, liu2020, sidhu}. The symmetric
logarithmic derivative provides a useful expression for the quantum
Fisher information and makes its relationship with measurement-based
estimation explicit; see, for example, \cite{braunstein, ercolessi}.

\medskip
For pure states, the geometric picture has a particularly concrete
form. A normalized vector in a complex Hilbert space determines a physical
state only up to an overall phase, so the space of pure states is a
complex projective space. The quantum geometric tensor describes
infinitesimal changes of these states. Its real part gives the quantum
metric, related with the quantum Fisher information matrix,
which measures distinguishability, while its imaginary part
is related to the Berry curvature. In this way, the tensor brings
together the statistical geometry of quantum estimation and the
differential geometry of quantum-state space \cite{cheng, hou, provost, vanderbilt}. 

\medskip
The aim of this paper is to introduce these connections through a
selection of basic definitions, derivations, and examples. We begin
with the classical Fisher information matrix and its role in parameter
estimation. We then introduce density matrices and positive
operator-valued measurements, and explain how the quantum Fisher
information arises from optimizing the classical Fisher information
over measurements. The next part develops the quantum geometric
tensor for pure states, discusses the Berry curvature, and illustrates
the ideas with a spin-\(\tfrac12\) system in a magnetic field. We
conclude the main discussion by relating the quantum geometric tensor
to the Fubini--Study metric and Kähler geometry. The appendix collect a quick recap of the
background and terminology regarding quantum mechanics and
complex-geometry, making this paper
self contained as much as possible.

\medskip
This work is meant to be useful to both mathematicians and physicists. For mathematicians, it offers physical motivation for the geometric notions introduced, showing how they arise from questions about quantum measurements and distinguishability. For physicists, it provides a self-contained mathematical framework for understanding these ideas and the geometric structures underlying several physical phenomena discussed in the literature.

\section*{Acknowledgements}
This research was supported by GNSAGA Indam, INFN Gast Initiative,
Horizon Europe EU projects MSCA-SE-2022 CaLIGOLA, id: 101086123,
MSCA-DN-2023 CaLiForNIA, id: 101119552, MSCA-SE-2026 LOGOS id:101341578 and MaGyQ id:101300167.

\section{Classical Information Theory}\label{info-theory}

\hspace*{1.5em} Classical information geometry studies statistical manifolds from a geometrical perspective. A statistical manifold is a differentiable manifold whose points represent probability distributions on a given sample space.
One of the central objects in classical information geometry is the Fisher Information Matrix. 
We will first define it 
and then we show that it defines a natural Riemannian metric on the statistical manifold, the Fisher-Rao metric. 
For more details, see \cite{amari, fz, smith, kay}. \\


\subsection{The Fisher information matrix}\label{sec:fim}
\hspace*{1.5em} We start with some fundamental definitions. 

\begin{definition}
    Let $p(x |\bm{\theta})$ be a probability distribution depending on the parameter $\bm{\theta} = (\theta_1,\ldots,\theta_n) \in \Theta \subseteq  \mathbb{R}^n$, where $\Theta$ 
    is called the \textit{parameter space}, and on a random variable $x$. If \(p_\theta:=p(x |\bm{\theta})\) is a smooth family of probability distributions we define \(\mathcal M=\{p_\theta:\theta\in\Theta\}\) as 
    \textit{the statistical model}. 
    When \(\mathcal M\) has the structure of a manifold we call it the \textit{statistical manifold}.

    We now define the \textit{Fisher information matrix} or just \textit{Fisher matrix} as follows
    \begin{equation}
        F_{ij}(x,\bm{\theta})= \textbf{E}_p [ \partial_{\theta_i} \log p(x|\bm{\theta}) \partial_{\theta_j} \log p(x|\bm{\theta}) ],
    \label{fisher_class}
    \end{equation}
    where $\textbf{E}_p [\cdot]$ stands for the expected value with respect to the probability distribution $p$. Concisely
    we also write: 
    \begin{equation*}
    F(x,\bm{\theta})= \textbf{E}_p [ \nabla \log p(x|\bm{\theta}) \nabla (\log p(x|\bm{\theta}))^T ],
\end{equation*}

where 
$\nabla \log p(x|\theta)$ is a column vector and $\nabla (\log p(x|\theta))^T$ a (transpose) row vector. 
\end{definition}


Note that the Fisher matrix depends on the logarithmic derivative 
$$
\frac{\partial \log p(x|\bm{\theta})}{\partial \theta_i} = \frac{\partial p(x|\bm{\theta})}{\partial \theta_i} / p(x|\bm{\theta}),\qquad 
 i=1,\ldots,n,
 $$
 which expresses the sensitivity of the probability distribution $p$ to the variations of the parameter $\bm{\theta}$ in the direction $\theta_i$. Hence, the Fisher matrix tells us, on average, how sensitive the data are to variations of $\bm{\theta}$. 

\medskip
As we shall presently see, the Fisher information matrix, whenever non singular, 
naturally defines a Riemannian metric on the statistical manifold $\mathcal M$, thus providing it with a Riemannian structure.
In what follows, for simplicity, we assume $p(x|\bm{\theta})$ to be a discrete probability; the general case being the same.

\begin{observation}

Let us consider the {relative} difference $\Delta$
between the probability distributions $p(x|\bm{\theta} + d\theta_i)$ and $p(x|\bm{\theta})$, whenever we
give a small perturbation of the parameter $\bm{\theta}$ in the direction $i$:
\begin{equation*}
    \Delta = \frac{p(x|\bm{\theta} + d\theta_i)-p(x|\bm{\theta})}{p(x|\bm{\theta})} \\
    \cong \frac{\frac{\partial p(x|\bm{\theta})}{\partial \theta_i}}{p(x|\bm{\theta})} d \theta_i = \frac{\partial \log p(x|\bm{\theta})}{\partial \theta_i} d \theta_i.
\end{equation*}

As $x$ is a random variable we can take the expected value of $\Delta$. However, we see that 
\begin{equation*}
\textbf{E}_p[\Delta] \cong  d \theta_i \frac{\partial}{\partial \theta_i} \sum_k p(x_k | \bm{\theta}) = 0.
\end{equation*}
Since it vanishes, this quantity provides no useful information for our purposes. We now go to a more
general setting of variation of parameters 
and we consider the variance of $\Delta$:
\begin{equation*}
   \textbf{E}_p[\Delta^2] - \textbf{E}_p[\Delta]^2 \cong  \sum_k p(x_k|\bm{\theta}) \frac{\partial \log p(x_k|\bm{\theta})}{\partial \theta_i} \frac{\partial \log p(x_k|\bm{\theta})}{\partial \theta_j} d \theta_i d \theta_j
\end{equation*}
where we use $\textbf{E}_p[\Delta]=0$. We then see that the variance of $\Delta$ giving
a measure of the infinitesimal distance between two probability distributions is expressed in terms of the Fisher matrix.
We can use the above equation to give euristically the definition of a scalar product on the tangent space of $\mathcal M$, that
whenever non degenerate is called the \textit{Fisher-Rao metric} on the statistical manifold $\mathcal M$:
\begin{equation*}
\begin{split}
    ds^2 &= g_{ij} d \theta^i d \theta^j \\
    g_{ij} &= \sum_k p(x_k|\bm{\theta}) \frac{\partial \log p(x_k|\bm{\theta})}{\partial \theta_i} \frac{\partial \log p(x_k|\bm{\theta})}{\partial \theta_j},  
\end{split}
\end{equation*}
which is represented by the Fisher matrix as in Equation (\ref{fisher_class}) for a discrete probability distribution. 
This gives us a geometric interpretation of the Fisher matrix. 
\end{observation}

We now establish the relation between the Fisher matrix and another key object in information geometry: the Kullback-Leibler divergence. 

\begin{definition}
    Let $p$ and $q$ be two discrete finite probability distributions. The \textit{Kullback-Leibler (KL) divergence} is defined as:
    \begin{equation*}
        \text{KL} (q(x |\bm{\theta}) \| p(x |\bm{\theta})) =  \sum_i q_i(x |\bm{\theta}) \log \frac{q_i(x |\bm{\theta})}{p_i(x |\bm{\theta})}.
    \end{equation*}
\end{definition}
This quantity measures how much $p$ and $q$ differ from each other. For more details, see \cite{fz}, though it is important
to stress that it is not a distance, since it is clearly not symmetric with respect to the two probability distributions $p$ and $q$.
We also notice that the Kullback-Leibler divergence could be given for the more general setting of probability distributions, see
\cite{ay} for more details.

\begin{proposition}
Let the notation be as above. Then 
    
\begin{equation*}
    \text{KL} \big( p(x |\bm{\theta} + d \theta_i) \| p(x|\bm{\theta}) \big) \cong \frac{1}{2} (d \theta_i)^T F(x, \bm{\theta})(d \theta_i) + \mathcal{O}(\|d \theta_i\|^3),
\end{equation*}

where $F(x,\bm{\theta})$ is the Fisher matrix.
\end{proposition} 

\begin{proof}
   This is obtained by expanding the logarithmic function in the KL divergence.
\end{proof}

\subsection{Parameter Estimation}\label{sec-cl-par}
\hspace*{1.5em} Let us consider a probability distribution $p$ that, for simplicity, depends on a single parameter $\theta \in \Theta \subseteq \mathbb{R}$; it is not hard to see the generalization to the multi-parameter (see \cite{kay}). Classical parameter estimation is a statistical technique that helps to find a reasonably good estimator $\hat{\theta}$ for the parameter $\theta$, when it is not possible to measure it directly from the physical system. In this setting, we only need to know the probability distribution of the observables that can be experimentally measured on the system, whose statistical properties are, in some way, affected by $\theta$. 

\begin{figure}[H]
    \centering
    \includegraphics[width = 14 cm]{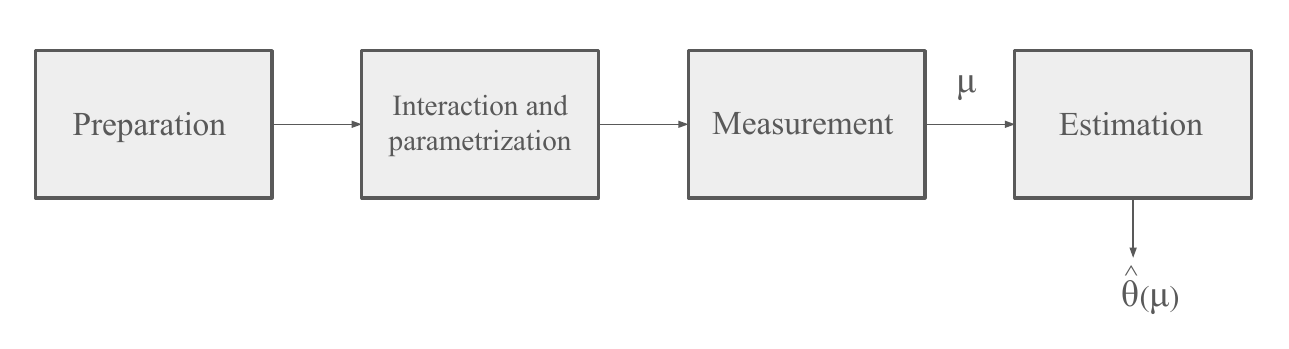}
    \caption{\textit{Scheme of parameter estimation.}}
    \label{figure1}
\end{figure}

Schematically, the parameter estimation procedure is illustrated in Figure \ref{figure1}. The state of the system is prepared, and then it is subject to an interaction with another system through a process that depends on the parameter $\theta$. Subsequently, a series of measurements is performed, from which the parameter is ultimately estimated. 

By repeating the same measurement procedures, we collect measurement outcomes in the form of vectors $\vec{\mu} = \{ \mu_1, \mu_2,\ldots,\mu_n\}$, where each \(\mu_i\) denotes the outcome of a measurement of a physical observable of the system, whose statistics depend on the parameter \(\theta\), and whose probability distribution is described by \(p(\vec{\mu}\mid\theta)\). If the $\mu_i$'s are independent from each other we have that $p(\vec{\mu} | \theta)=\prod_{i=1}^n p(\mu_i | \theta)$. From now on the $\mu_i$'s are always considered independent. \\

The estimator of $\theta$ is a map $\hat{\theta}$ from the set of measurements outcomes $M$ to the parameter space $\Theta$:

\begin{equation*}
\begin{split}
    \hat{\theta} : \, & M \subseteq \mathbb{R}^n \rightarrow \Theta \subseteq \mathbb{R} \\
    & \vec{\mu}=\{ \mu_1,\ldots,\mu_n \} \mapsto \hat{\theta}(\vec{\mu})=\hat{\theta}(\mu_1,\ldots,\mu_n).
\end{split}
\end{equation*}

Its expected value is 

\begin{equation}
    \textbf{E}_p [\hat{\theta}] = \sum_{\vec{\mu}} p(\vec{\mu} | \theta)\hat{\theta}(\vec{\mu})
    \label{eq2},
\end{equation}

and the variance reads

\begin{equation*}
    (\Delta \hat{\theta})^2 = \sum_{\vec{\mu}}p(\vec{\mu} | \theta)\left[\hat{\theta}(\vec{\mu}) - \textbf{E}_p [ \hat{\theta}]\right]^2,
\end{equation*}

where we sum over many repetitions of the measurements, assuming that we are in the discrete case. 

\begin{definition}
    We define the \textit{bias of an estimator} as the difference between the expected value of the estimator and the true value of the parameter $b_{\hat{\theta}}=  \textbf{E}_p [\hat{\theta}] - \theta$ and we say that $\hat{\theta}$ is an \textit{unbiased estimator} if $\textbf{E}_p [ \hat{\theta} ] = \theta$, for $\theta \in \Theta$. 
    Furthermore, the estimator is said to be \textit{consistent} if $\hat{\theta}(\vec{\mu}) \rightarrow \theta$ for $n \rightarrow \infty$ and \textit{efficient} if it has the lowest possible variance.
\end{definition} 

The goal of parameter estimation is to find an unbiased, consistent and efficient estimator for $\theta$. 
Now, the question is whether we have a lower bound for the variance, so that we can minimize it. Surprisingly, for an unbiased estimator and $N$ independent measurements it exists and it is called the \textit{Cramér-Rao inequality}.

\begin{proposition} \textit{  Let the notation be as above, $\hat{\theta}$ an unbiased estimator and $\mu_i$'s independent measurable physical quantities, for $i=1,\ldots,n$. Then}

    \begin{equation}
    (\Delta \hat{\theta})^2 \geq \frac{1}{n \cdot F(\mu, \theta)},
    \label{cramer_class}
    \end{equation}

\textit{where $F(\mu, \theta)$ is the Fisher matrix 
for a single measurement $\mu = \mu_i$.}
\label{prop16}
\end{proposition}

\begin{proof}
    We start with the probability of a single measurable quantity $p(\mu|\theta)$, and we will generalize later. 
    We rearrange Equation (\ref{eq2}) and take the derivative with respect to $\theta$:
    \begin{equation}
    \begin{split}
        0 &= \frac{\partial }{\partial \theta} \left( \sum_{\mu}p(\mu|\theta)\left[\hat{\theta} - \textbf{E}_p [ \hat{\theta} ]\right] \right) \\
        &= \sum_{\mu}\left(\frac{\partial }{\partial \theta} p(\mu|\theta)\right)\left[\hat{\theta} - \textbf{E}_p [ \hat{\theta} ]\right] + \sum_{\mu}p(\mu|\theta)\frac{\partial }{\partial \theta}\left[\hat{\theta} - \textbf{E}_p [ \hat{\theta} ]\right] .
    \label{eq4}
    \end{split}
    \end{equation}

    The estimator itself does not depend on the parameter, so $\frac{\partial}{\partial \theta} \hat{\theta}(\mu) = 0$. Furthermore, if the estimator is unbiased we have that $\frac{\partial}{\partial \theta} \textbf{E}_p [ \hat{\theta} ] = 1$ and $\sum_{\mu}p(\mu|\theta)=1$. 
    Thus, Equation (\ref{eq4}) becomes 

    \begin{equation*}
        \sum_{\mu}\left(\frac{\partial }{\partial \theta} p(\mu|\theta)\right)\left[\hat{\theta} - \textbf{E}_p [ \hat{\theta} ]\right]=1.
    \end{equation*}

    We now use the property $\frac{\partial}{\partial \theta} \log f(\theta) = \frac{f'(\theta)}{f(\theta)}$

    \begin{equation}
        \sum_{\mu}p(\mu|\theta)\left(\frac{\partial }{\partial \theta} \log p(\mu|\theta)\right)\left[\hat{\theta} - \textbf{E}_p [ \hat{\theta} ]\right]=1.
    \label{eq5}
    \end{equation}

    For two random variables $x$ and $y$, the Cauchy-Schwarz inequality can be written as 

    \begin{equation*}
        \left( \textbf{E}_p[ x^2 ] \textbf{E}_p[  y^2 ] \right)^{\frac{1}{2}} \geq \big|\textbf{E}_p[ xy ]\big|.
    \end{equation*}

    We apply it to Equation (\ref{eq5}) 

    \begin{equation*}
        \textbf{E}_p\left[  \left(\frac{\partial }{\partial \theta} \log p(\mu|\theta)\right)^2  \right] \textbf{E}_p\left[  \left[\hat{\theta} - \textbf{E}_p [ \hat{\theta} ]\right]^2 \right] \geq 1.
    \end{equation*}

    However, 
    \begin{equation*}
        \textbf{E}_p\left[  \left[\hat{\theta} - \textbf{E}_p [ \hat{\theta} ]\right]^2 \right] = (\Delta \hat{\theta})^2,
    \end{equation*}
    
    so we obtain at the end

    \begin{equation*}
        (\Delta \hat{\theta})^2 \geq \frac{1}{\textbf{E}_p\left[  \left(\frac{\partial }{\partial \theta} \log p(\mu|\theta)\right)^2 \right]} = \frac{1}{F(\mu, \theta)},
    \end{equation*}

    where 

    \begin{equation}
        F(\mu, \theta) = \textbf{E}_p\left[  -\frac{\partial^2 }{\partial \theta^2} \log p(\mu|\theta) \right]
    \label{eq6}
    \end{equation}

    is the Fisher matrix. 

    It is now straightforward to generalize to the case of \(N\) independent measurements, 
    thanks to the property of logarithms 
    \begin{equation*}
        \begin{split}
            \log p(\vec{\mu}|\theta)&=\log \prod_{i=1}^n p(\mu_i | \theta) = \sum_{i=1}^n \log p(\mu_i | \theta) \Rightarrow \\
            F(\vec{\mu}, \theta)^{(n)} &=  \textbf{E}_p\left[  -\frac{\partial^2 }{\partial \theta^2} \sum_{i=1}^n \log p(\mu_i | \theta) \right] = \sum_{i=1}^n F(\mu_i|\theta)= n \cdot F(\mu_1, \theta),
        \end{split}
    \end{equation*}

    where we choose $\mu_1$ without loss of generality.
    
    This finally leads us to the Cramér-Rao inequality
    \begin{equation}\label{cramer-rao}
        (\Delta \hat{\theta})^2 \geq \frac{1}{n \cdot F(\mu, \theta)},
    \end{equation}
    where $\mu$ can be any of the $\mu_i$'s.

\end{proof} 
\section{Quantum Information}\label{qinfo}

\hspace*{1.5em} 
In this section we want to generalize the theory seen so far to the quantum setting.
For more details about this section see \cite{braunstein, ercolessi, liu2020, paris, sidhu}. 

\subsection{Density Matrix}\label{sec:dm}
    
\hspace*{1.5em} 
{In quantum mechanics, the state of a physical system can be described by the state-vector formalism, in which pure states are represented by rays in a Hilbert space (see Appendix~\ref{app:quantum-mechanics}).}
An alternative, but equivalent, formulation 
is the {\sl density operator formalism}. It provides a more general description of quantum states, allowing both pure states and statistical mixtures to be represented by a single operator. 
Let us now give its definition.

\begin{definition}
    A \textit{density operator} on a complex Hilbert space $\mathcal{H}$ is an operator $\rho$ that satisfies the following properties:
\begin{enumerate}[label = (\roman*)]
    \item it is \textit{self-adjoint}: $\rho^\dagger=\rho$; 
    \item  it is \textit{positive semidefinite}: $\rho\geq 0$;
    \item it is \textit{normalized}: $tr(\rho)=1$.
\end{enumerate}
\end{definition}

For a finite dimensional Hilbert space, if we fix an orthonormal basis, 
the density operator can be represented by a matrix.

\begin{definition}  
    A \textit{density matrix} is the matrix representation of a density operator $\rho$ with respect to a fixed orthonormal basis $\{|e_i\rangle\}_{i=1}^{n}$ of $\mathcal{H}$. Its matrix elements are defined as
    \[
        \rho_{ij} = \langle e_i|\rho|e_j\rangle,
        \qquad i,j=1,\ldots,n.
    \]
    The resulting matrix $\rho=(\rho_{ij})$ is Hermitian, positive semidefinite and has unit trace.
\end{definition}

{All the postulates of quantum mechanics can be reformulated in terms of the density operator as follows. 
The state of a system is now described by a density operator $\rho$.
The evolution of a system is described by a unitary transformation $U$ such that $\rho\rightarrow U\rho U^\dagger$. 
A quantum measurement on a system in the state $\rho$ with outcome $\mu$ has probability $p_\mu=tr(M_\mu^\dagger M_\mu \rho)$ to occur and the final
state becomes 
$$
\rho'=\frac{M_\mu\rho M^\dagger_\mu}{tr(M^\dagger_\mu M_\mu \rho)}. 
$$

In the density operator formalism, quantum states can be classified into two categories: pure states and mixed states, which are introduced below.
}

\begin{definition}
    A density matrix is said to be \textit{pure} if it has the form 
    \begin{equation*}
        \rho=\ket\phi \bra\phi
    \end{equation*}
    for $\ket\phi \in \mathcal{H}$ and $\bra{\phi} \in \mathcal{H}^*$ its dual, while, if $\mathcal{H}$ is $n$-dimensional 
    \begin{equation*}
        \rho=\frac{1}{n} \cdot \mathbb{I}
    \end{equation*}
    is called \textit{fully mixed}. 
\end{definition}

In particular, we have the following lemma.

\begin{lemma}
    \textit{A density operator $\rho$ is pure if and only if $tr(\rho^2)=1$, while it is mixed if and only if $0<tr(\rho^2)<1$.}
\end{lemma}

A \textit{mixed} density matrix is
written as a convex combination of pure-state density matrices, although
this decomposition is generally not unique. In particular, let $\ket{\phi_s} \in \mathcal{H}$ a normalized quantum state, for $s=1,\ldots,m$. 
Then, we can write the \textit{pure-state decomposition} of the density matrix as
    \begin{equation}
        \rho = \sum_{s=1}^m p_s \ket{\phi_s}\bra{\phi_s},
    \label{dens_mat}
    \end{equation}
where each $p_s$ can be interpreted as a classical probability 
such that $0 \leq p_s \leq 1$, $\sum_s p_s = 1$. 
Note that $p_s$ is the probability that
the system  is prepared in the state $\ket{\phi_s}$. 



\subsection{Quantum Parameter Estimation}

\hspace*{1.5em} {Quantum measurements (see Appendix \ref{app:quantum-mechanics}) can be described using measurement operators $\{M_\mu\}_\mu$. However, a more general and convenient framework is provided by the so-called Positive Operator-Valued Measures (POVMs). In fact, they represent the simplest way by which one can study general measurement statistics without the necessity for knowing the post-measurement state.
 \begin{definition}
     Let $\{M_\mu\}_\mu$ be measurement operators performed upon a quantum system in the state $\rho$, where $\mu$ labels the possible measurement outcomes. A \textit{Positive Operator-Valued Measure (POVM)} is a family of positive semidefinite operators $\{\Pi_\mu\}_\mu$ such that each POVM element is defined as 
     \begin{equation*}
         \Pi_\mu = M_\mu^\dagger M_\mu.
     \end{equation*}
     They satisfy the completeness condition $\sum_\mu\Pi_\mu=\mathbb{I}$ and the probability that the outcome $\mu$ occurs now reads 
     \begin{equation}
         p_\mu=tr(\Pi_\mu\rho)
        \label{born_2}
     \end{equation}
     Equation (\ref{born_2}) is called \textit{Born rule}.
 \end{definition}
 }

{Now, following the same reasoning as in Section \ref{sec-cl-par}, let us consider a quantum parameter estimation problem in which the state of the system is described by a density matrix \(\rho(\lambda)=\rho_\lambda\), depending on an unknown parameter \(\lambda\in\Lambda\subseteq\mathbb{R}\). \\
The estimation procedure, schematically represented in Figure \ref{figure1}, is analogous to the classical case, although its physical interpretation is slightly different. We begin by preparing a quantum system in an initial state described by a density operator \(\rho\). The system is then allowed to evolve under the action of a Hamiltonian \(H\), giving rise to the parametrized state
\[
\rho_\lambda=e^{-i\lambda H}\rho e^{i\lambda H}.
\]
A measurement is subsequently performed on the evolved state. In the most general setting, this measurement is described by a POVM, \(\{\Pi_\mu\}_{\mu\in\mathcal O}\), where \(\mathcal O\) denotes the set of possible measurement outcomes. \\
It is important to point out that \(\lambda\) is, in general, not a quantum observable. Rather, the aim is to estimate its value by measuring an observable whose statistics depend on \(\lambda\). \\
The measurement procedure is then repeated \(r\) times on independently prepared copies of the same quantum state \(\rho_\lambda\). The resulting composite state is given by
\[
\rho_\lambda^{(r)}=\rho_\lambda^{\otimes r}.
\]
If the same POVM is performed independently on each copy, the corresponding measurement on the composite system is described by the POVM elements
\[
\Pi_{\vec{\mu}}=\bigotimes_{i=1}^{r}\Pi_{\mu_i},
\]
where \(\vec{\mu}=(\mu_1,\ldots,\mu_r)\in\mathcal O^r\) denotes the sequence of measurement outcomes. \\
According to the Born rule, the probability of obtaining a given sequence of outcomes is
\begin{equation}
\begin{split}
p(\vec{\mu}|\lambda)
&=\operatorname{tr}\left(
\Pi_{\vec{\mu}}\rho_\lambda^{(r)}
\right)\\
&=\prod_{i=1}^{r}\operatorname{tr}\left(
\Pi_{\mu_i}\rho_\lambda
\right),
\label{born}
\end{split}
\end{equation}
where the last equality follows from the tensor-product structure of both the state and the measurement. \\
An estimator of \(\lambda\) is then defined as a map from the space of possible outcome sequences to the parameter space:
\begin{equation*}
\begin{split}
   \hat{\lambda}:\mathcal O^r&\longrightarrow\Lambda\subseteq\mathbb R\\
   \vec{\mu}&\longmapsto\hat{\lambda}(\vec{\mu}).
\end{split}
\end{equation*}
In the following section, we will derive the quantum version of the Cramér-Rao bound, extending the classical result introduced in Equation \eqref{cramer_class} to the quantum estimation framework.}

\subsection{Quantum Fisher Information Matrix}
\hspace*{1.5em} We now derive the quantum counterpart of the Fisher information matrix.






The classical Fisher information associated with the outcome distribution in Equation (\ref{born}) is given, by its very definition  (see Definition \ref{fisher_class}), as follows:
\[
F(\{\Pi_{\vec{\mu}}\},\lambda)
=
\sum_{\vec{\mu}}
p(\vec{\mu}\mid\lambda)
\left(
\frac{\partial}{\partial\lambda}
\log p(\vec{\mu}\mid\lambda)
\right)^2
=
\sum_{\vec{\mu}}
\frac{
\big(\partial_\lambda p(\vec{\mu}\mid\lambda)\big)^2
}{
p(\vec{\mu}\mid\lambda)
},
\]
where the sum is over outcomes with nonzero probability. Thus, we observe that now the
Fisher information depends on the chosen POVM, because different
measurements can produce different outcome distributions.

{Since the Fisher Information is additive for independent measurements, as we saw in the proof of Proposition \ref{prop16}, from now on we will just consider $F(\{\Pi_{\mu}\},\lambda)$.} 
In other words, we take $\mu$ as a scalar and not a vector. 

\begin{definition}
The quantum Fisher information is the maximum of the classical Fisher
information over all POVMs:
\begin{equation}
    F_Q(\lambda)
=
\max_{\{\Pi_{\mu}\}}
F(\{\Pi_{\mu}\},\lambda).
\label{fisher_quant}
\end{equation}
\end{definition}

The classical Fisher information quantifies the information about
\(\lambda\) obtained from a specific measurement, whereas the quantum
Fisher information quantifies the maximum information obtainable by
optimizing, i.e. taking the maximum, over all measurements.


Let us study Equation (\ref{fisher_quant}) more in detail in order to find an explicit expression for $F_Q$. 
We first introduce the symmetric logarithmic derivative and then the key definition of quantum Fisher matrix.

\begin{definition}
Let the notation be as above. We define the \textit{symmetric logarithmic derivative} $L(\lambda) = L_{\lambda}$ implicitly as
    \begin{equation}
    \frac{\partial \rho_{\lambda}}{\partial \lambda}  = \frac{L_{\lambda} \rho_{\lambda} + \rho_{\lambda} L_{\lambda}}{2}.
\label{sym_log}
\end{equation}
\end{definition}

For simplicity, we will write $\frac{\partial \rho_{\lambda}}{\partial \lambda} = \partial_{\lambda} \rho_{\lambda}$.

We define the \textit{quantum Fisher matrix} as:
\begin{equation}\label{qfisher}
F_Q = tr(\rho_{\lambda} L_{\lambda}^2)
\end{equation}

 \begin{proposition}
    \textit{Let $F(\{\Pi_{\mu}\},\lambda)$ be the Fisher matrix, $\rho_{\lambda}$ a density operator depending on the parameter $\lambda$ and $F_Q$ the quantum Fisher matrix.
    Then}
    \begin{equation}
        F_Q = tr(\rho_{\lambda} L_{\lambda}^2) \geq F(\{\Pi_{\mu}\},\lambda),
    \label{eq11}
    \end{equation}
\end{proposition}

\begin{proof}
    Let us rewrite the Fisher information in Equation (\ref{eq6}) as

    \begin{equation*}
        F(\{\Pi_{\mu}\},\lambda) = \sum_{\mu} \frac{1}{p(\mu|\lambda)} \left( \frac{\partial }{\partial \lambda} p(\mu|\lambda) \right)^2
    \end{equation*}

    and substitute Equation (\ref{born_2}) 

    \begin{equation*}
        F(\{\Pi_{\mu}\},\lambda) = \sum_{\mu} \frac{\big( tr(\Pi_{\mu} \partial_{\lambda}\rho_{\lambda}) \big)^2}{tr(\Pi_{\mu} \rho_{\lambda})} .
    \end{equation*}

    It is possible to verify (see \cite{braunstein}) 
    that 
    \begin{equation*}
        tr(\Pi_{\mu} \partial_{\lambda}\rho_{\lambda}) = \Re \big( tr(\rho_{\lambda}\Pi_{\mu}L_{\lambda}) \big),
    \end{equation*}
    where $\Re$ denotes the real part.
    The Fisher matrix becomes 
    \begin{equation*}
        F(\{\Pi_{\mu}\},\lambda) = \sum_{\mu} \frac{ \Big[\Re \big( tr(\rho_{\lambda}\Pi_{\mu}L_{\lambda}) \big)\Big]^2}{tr(\Pi_{\mu} \rho_{\lambda})} .
    \end{equation*}

    {Since $[\Re(z)]^2\leq|z|^2, \, z\in \mathbb{C}$}, we now find an upper bound for $F(\{\Pi_{\mu}\},\lambda)$: 
    \begin{equation*}
    \begin{split}
        F(\{\Pi_{\mu}\},\lambda) &\leq \sum_{\mu} \left| \frac{ tr(\rho_{\lambda}\Pi_{\mu}L_{\lambda})}{\sqrt{tr(\Pi_{\mu} \rho_{\lambda})}} \right|^2 \\
        &= \sum_{\mu} \left| tr\Big( \frac{ \sqrt{\rho_{\lambda}} \sqrt{\Pi_{\mu}}}{\sqrt{tr(\Pi_{\mu} \rho_{\lambda})}} \sqrt{\Pi_{\mu}} L_{\lambda} \sqrt{\rho_{\lambda}}\Big) \right|^2. \\
    \end{split}
    \end{equation*}

    Applying the Schwarz inequality, which for two operators $O$ and $P$ is given by
    \begin{equation*}
        |tr O^{\dagger}P|^2 \leq tr(O^{\dagger}O)tr(P^{\dagger}P),
    \end{equation*} 
    yields
    \begin{equation*}
    \begin{split}
        F(\{\Pi_{\mu}\},\lambda) &\leq \sum_{\mu} tr(\Pi_{\mu} L_{\lambda} \rho_{\lambda} L_{\lambda}) \\
        &= tr(L_{\lambda} \rho_{\lambda} L_{\lambda}) = tr(\rho_{\lambda} L_{\lambda}^2)
        =F_Q,
    \end{split}
    \end{equation*}
    
    {where we considered   
    \begin{equation*}
        O^\dagger=\frac{ \sqrt{\rho_{\lambda}} \sqrt{\Pi_{\mu}}}{\sqrt{tr(\Pi_{\mu} \rho_{\lambda})}}, \quad P=\sqrt{\Pi_{\mu}} L_{\lambda} \sqrt{\rho_{\lambda}}
    \end{equation*}}
    
    and in the last two steps we used the completeness condition of POVM's and the cyclicity of the trace.
    %
\end{proof}

\begin{observation}
    Even if the quantum Fisher information matrix is called "matrix", for a single parameter it is actually a number. For multiple parameters $\bm{\lambda} = (\lambda_1, \ldots, \lambda_n) \in \mathbb{R}^n$, the symmetric logarithmic derivative is defined for each parameter as $\partial_i\rho=\frac{1}{2}(\rho L_i + \rho L_i)$ and the quantum Fisher matrix becomes
    \begin{equation*}
        (F_Q)_{ij}=\frac{tr(\rho L_iL_j + \rho L_jL_i)}{2}.
    \end{equation*}
\end{observation}

The definition of the quantum Fisher information matrix allows us to introduce the \textit{Quantum Cramér-Rao bound}. 

\begin{equation}
    (\Delta \hat{\lambda})^2 \geq \frac{1}{n \cdot F_Q},
\end{equation}

which is the quantum analogue of its classical counterpart, the Cramér-Rao bound (\ref{cramer_class}).

\subsection{Classical and Quantum Fisher Information matrix}

\hspace*{1.5em} In order to see, again, how $F$ and $F_Q$ are related to each other, let us write the quantum Fisher information matrix in terms of a fixed orthonormal basis. 

We start with the following proposition. 

\begin{proposition}
   \textit{ Let $\{ \ket{\phi_i} \}$ be an orthonormal (ON) basis of $\mathcal{H}$ such that $\rho \ket{\phi_i} = p_i \ket{\phi_i}$ $i=1,\ldots,dim(\mathcal{H})=n$ (i.e. $\{ \ket{\phi_i} \}$ is the set of eigenvectors of $\rho$), $r$ the rank of $\rho$ and the rest of the notation as above. Then }

    \begin{equation}
        F_Q = \sum_{i=1}^r \frac{1}{p_i}(\partial_\lambda p_i)^2 + \sum_{i=1}^r \sum_{j=1}^n \frac{4p_i(p_i-p_j)^2}{(p_i+p_j)^2} |\braket{\phi_i | \partial_\lambda \phi_j}|^2.
    \label{eq14}
    \end{equation}
\label{prop41}
\end{proposition}

\begin{proof}
    In order to prove Proposition \ref{prop41} we divide the proof in three steps. 

    \begin{enumerate}[label = \textit{Step \arabic*:}]
        \item First of all we express $F_Q$ with respect to the ON basis.

        We start from Equation (\ref{eq11}) (where we dropped $\lambda$ for simplicity)

        \begin{equation*}
        \begin{split}
            F_Q &= tr(\rho L^2) = \sum_i \bra{\phi_i} \rho L^2 \ket{\phi_i} = \sum_{i,j} \bra{\phi_i} \rho \ket{\phi_j} \bra{\phi_j} L^2 \ket{\phi_i} = \\
            &= \sum_i p_i  \bra{\phi_i} L^2 \ket{\phi_i} = \sum_{i,j} p_i \bra{\phi_i} L \ket{\phi_j} \bra{\phi_j} L \ket{\phi_i}.
        \end{split}
        \end{equation*}

        At the end we obtain

        \begin{equation}
            F_Q = \sum_{i=1}^r \sum_{j=1}^n p_i L_{ij} L_{ji},
        \label{eq15}
        \end{equation}

        where the first sum is over $i=1,\ldots,r$ because $p_i = 0$ if $i>r$. 

        \item We now want to find an expression for the matrix elements $L_{ij}$ of $L$. 

        In order to do so, we remember that we can write the $(i,j)$ element of a $N \times N$ matrix $A$ as $A_{ij} = \bra{\phi_i} A \ket{\phi_j}$. 

        We first calculate the matrix element of $\partial_\lambda \rho$ using the definition of symmetric logarithmic derivative as in Equation (\ref{sym_log}) and the fact that $\rho \ket{\phi_i} = p_i \ket{\phi_i}$, obtaining 

        \begin{equation*}
        \begin{split}
            (\partial_\lambda \rho)_{ij} &= \bra{\phi_i} \partial_\lambda \rho \ket{\phi_j} = \frac{1}{2} \bra{\phi_i} L\rho + \rho L \ket{\phi_j} = \\
            &= \frac{1}{2} \left( \bra{\phi_i} L p_j \ket{\phi_j} + \bra{\phi_i} p_i L \ket{\phi_j} \right) = \frac{p_i + p_j}{2} L_{ij}.
        \end{split}
        \end{equation*}

        Now, we only have to invert the equation 

        \begin{equation}
            L_{ij} = \frac{2 (\partial_\lambda \rho)_{ij}}{p_i + p_j}.
        \label{eq16}
        \end{equation}

        \item In this last step, we just have to "assemble" everything we have found so far. In particular, we substitute Equation (\ref{eq16}) in Equation (\ref{eq15}) 

        \begin{equation}
            F_Q = \sum_{i=1}^r \sum_{j=1}^n 4 p_i \frac{(\partial_\lambda \rho)_{ij} (\partial_\lambda \rho)_{ji}}{(p_i + p_j)^2}.
        \label{eq17}
        \end{equation}

        We rewrite $(\partial_\lambda \rho)_{ij}$ using again $\rho \ket{\phi_i} = p_i \ket{\phi_i}$:

        \begin{equation}
            (\partial_\lambda \rho)_{ij} = \delta_{ij} \partial_\lambda p_i + (p_j - p_i) \braket{\phi_i | \partial_\lambda \phi_j},
        \label{eq18}
        \end{equation}

        and also the orthonormality  

        \begin{equation*}
            0 = \partial_\lambda \big( \braket{\phi_i | \phi_j} \big) = \braket{\partial_\lambda \phi_i | \phi_j} + \braket{\phi_i | \partial_\lambda \phi_j}.
        \end{equation*}

        We notice from Equation (\ref{eq18}) that if $i \neq j$, 
        {$(\partial_\lambda \rho)_{ji} =\overline{ (\partial_\lambda \rho)_{ij}}$}. 
        
        Hence, we can divide the sum of Equation (\ref{eq17}) in two terms, one for $i=j$ and one for $i \neq j$ and, in the latter, we write $|(\partial_\lambda \rho)_{ij}|^2$ instead of $(\partial_\lambda \rho)_{ij} (\partial_\lambda \rho)_{ji}$

        \begin{equation*}
             F_Q = \sum_{i=1}^r \frac{1}{p_i}(\partial_\lambda p_i)^2 + \sum_{i=1}^r \sum_{i \neq j, j=1}^n \frac{4p_i|(\partial_\lambda \rho)_{ij}|^2}{(p_i+p_j)^2} .
        \end{equation*}
        
        We substitute in Equation (\ref{eq17}) the expression we obtained in Equation (\ref{eq18}) and finally we arrive at Equation (\ref{eq14}). 
    \end{enumerate}
\end{proof}

It is interesting to note that the first term of Equation (\ref{eq14}) coincides with the classical Fisher matrix, while the second has a quantum nature. \\

We conclude with some remarks regarding the 
quantum Fisher information matrix for pure states, for more details see
\cite{sidhu}.

Let $\rho = \ket{\phi} \bra{\phi}$ be the density matrix of a pure state and let $\ket{\phi}$ evolve so that  

\begin{equation*}
    \ket{\phi} \mapsto U \ket{\phi} = \ket{\phi'},
\end{equation*}

where $U=e^{iH\lambda}$ is a unitary evolution operator and $H$ the Hamiltonian of the system. 

Then, the following equality holds

\begin{equation}
    F_Q = 4 (\Delta H)^2,
\label{eq19}
\end{equation}

where $(\Delta H)^2$ is the variance of $H$ that can be also written as 

\begin{equation*}
    (\Delta H)^2 = \bra{\phi} (H - \textbf{E}_p [ H ])^2\ket{\phi},
\end{equation*}

while $H$ is

\begin{equation*}
    H = -i U^\dagger \frac{d U}{d \lambda}.
\end{equation*}

By substituting the previous expressions in Equation (\ref{eq19}), we can obtain the expression of the quantum Fisher information matrix for pure states 

\begin{equation}
    F_Q = 4 \left[ \frac{d \bra{\phi(\lambda)}}{d \lambda} \frac{d \ket{\phi(\lambda)}}{d \lambda} - \left| \frac{d \bra{\phi(\lambda)}}{d \lambda} \ket{\phi(\lambda)} \right|^2 \right].
\label{fisher_quant_single}
\end{equation}

We will see later that this is an important result. 

{
\begin{observation}
Note that, for an arbitrary quantum state (i.e. either pure or mixed), the following upper bound holds for the quantum Fisher information matrix
\begin{equation*}
    F_Q \leq 4(\Delta H)^2,
\end{equation*}
where equality holds only for pure states.
\end{observation}}

\section{Quantum Geometric Tensor} 

\hspace*{1.5em} Complex projective geometry and Hermitian metrics were independently investigated by Fubini and Study at the beginning of the twentieth century
\cite{fubini, study}.
The connection between the resulting Fubini–Study metric and quantum information geometry, however, was established much later by mathematical physicists \cite{provost}.
 
In this section, we examine the geometrical aspects of quantum information theory, focusing in particular on the notion of distinguishability of quantum states, i.e. the distance between them in the quantum phase space, which is strictly related to the concept of distinguishability in quantum estimation theory. 
For more details about this section, \cite{austrich, cheng, hou, provost, vanderbilt}.

\subsection{Quantum Geometric Tensor: a Physical Perspective}


\hspace*{1.5em} In this section we focus on pure quantum states, represented by normalized vectors in the Hilbert space. We 
employ the state-vector formulation, temporarily setting aside the 
Dirac’s bra-ket notation.

\medskip
Let us derive the notion of quantum geometric tensor using a physical approach.
Let $\mathcal{S(H)}$ 
denote the unit sphere of normalized vectors in the Hilbert space \(\mathcal H\). 
Consider a set $\{\phi(\bm{\lambda})\}$ in $\mathcal{S(H)}$, depending
smoothly on a parameter $\bm{\lambda} = (\lambda_1, \ldots, \lambda_n) \in \mathbb{R}^n$.
Let $h$ be a positive definite Hermitian product on $\mathcal H$.
Our starting point is the squared distance between two infinitesimally close states 
$||\phi(\bm{\lambda})-\phi(\bm{\lambda}+d\bm{\lambda})||^2$, that can be written as
\begin{equation}
    \begin{split}
        ||\phi(\bm{\lambda})-\phi(\bm{\lambda}+d\bm{\lambda})||^2 &\cong h \big(\phi(\bm{\lambda})-\phi(\bm{\lambda}+d\bm{\lambda}), \phi(\bm{\lambda})-\phi(\bm{\lambda}+d\bm{\lambda})\big) \\
        &=h\left( \frac{\partial \phi}{\partial \lambda_i}, \frac{\partial \phi}{\partial \lambda_j}  \right)d\lambda_i d\lambda_j.
    \end{split}
\label{eq21}
\end{equation}
The geometric structure underlying this expression becomes more clear by considering the decomposition of the Hermitian product $h$ into its real and imaginary parts. This observation is formalized in the following proposition, whose proof is a simple calculation
(see also Appendix \ref{app:cmplx} for more details).

\begin{proposition}
    \textit{Let $h$ be a Hermitian product. Then, it can be decomposed as}
    \begin{equation*}
        h = \gamma - i\sigma,
    \end{equation*}
    \textit{where $\gamma=\Re(h)$ is the real part of $h$ and $\sigma = -\Im(h)$ is the 
    negative imaginary part of $h$. Moreover, $\gamma$ is a usual scalar product and $\sigma$ is an antisymmetric bilinear form.} 
\label{prop51}
\end{proposition}

Thanks to Proposition \ref{prop51}, we can now separate the Hermitian product in Equation (\ref{eq21})
in its real and imaginary parts: 
\begin{equation}
\begin{split}
    &h(\partial_i \phi, \partial_j \phi) = \gamma_{ij} - i\sigma_{ij} \quad \text{with} \quad \left( \frac{\partial \phi}{\partial \lambda_i} \right) = \partial_i \phi \\
    &\Rightarrow ||\phi(\bm{\lambda})-\phi(\bm{\lambda}+d\bm{\lambda})||^2 \cong (\gamma_{ij} - i\sigma_{ij})d\lambda_i d\lambda_j ,
\label{eq22}
\end{split}
\end{equation}

where, as it is obvious from Proposition \ref{prop51},
\begin{equation*}
    \gamma_{ij} = \gamma_{ji} \quad \text{and} \quad \sigma_{ij} = -\sigma_{ji}.
\end{equation*}
Since $\sigma_{ij}$ is antisymmetric and $d\lambda_i d\lambda_j$ is symmetric, for the properties of tensors, the term $\sigma_{ij}d\lambda_i d\lambda_j$ vanishes in Equation (\ref{eq22}). 

Thus, we obtain

\begin{equation}
    ||\phi(\bm{\lambda})-\phi(\bm{\lambda}+d\bm{\lambda})||^2 \cong \gamma_{ij}d\lambda_i d\lambda_j.
\end{equation}

\begin{observation}
    If we interpret the expression $||\phi(\bm{\lambda})-\phi(\bm{\lambda}+d\bm{\lambda})||^2$ as the distance between two quantum states, it can be observed that the imaginary part of $h$ does not give any contribution to it, but only the real part of $h$ does. 
\end{observation}

We can conclude that $\gamma_{ij}$ represents a metric tensor on the quantum state space $\mathcal{S(H)}$.

It is now useful to introduce a transformation that plays a central role in the geometric description of quantum states.

\begin{definition}
Let the notation be as above. We define the \textit{parameter-dependent gauge transformation} as

    \begin{equation}
    \phi(\bm{\lambda}) \mapsto \phi'(\bm{\lambda})=e^{i\alpha(\bm{\lambda})}\phi(\bm{\lambda}),
    \label{eq24}
    \end{equation}

    where $\alpha(\bm{\lambda})$ is a real function.  We say that a quantity $\chi(\phi(\bm{\lambda}))$ that depends on the quantum state $\phi(\bm{\lambda})$ is \textit{gauge invariant} 
    $\chi(\phi'(\bm{\lambda})) =\chi(\phi(\bm{\lambda}))$.
\end{definition}

As long as the global phase factor \(e^{i\alpha(\boldsymbol{\lambda})}\) of \(\phi'(\boldsymbol{\lambda})\) is not physically observable, as is generally the case in quantum mechanics, $\phi'(\bm{\lambda})$ and $\phi(\bm{\lambda})$ describes the same physical system (or, mathematically, the same point on the state space). This property of quantum physical states implies that they no longer live on $\mathcal{S(H)}$, but on the complex projective Hilbert space $\mathbb{P}(\mathcal{H}) = \mathcal{S(H)}/U(1)$ i.e. we identify
two states $\phi,\phi' \in \mathcal{S(H)}$ if and only if $\phi'=e^{i\alpha}\phi$. 
Therefore, the space's metric 
can no longer be $\gamma_{ij}$, since such metric is not gauge invariant, i.e.
$\gamma_{ij}$ is not invariant under the transformation in Equation (\ref{eq24}):
$$
\gamma'_{ij}=\Re\big(h(\partial_i \phi', \partial_j \phi')\big)\neq \gamma_{ij}. 
$$
After a simple calculation, it is possible to show that $\gamma_{ij}$ transforms under Equation (\ref{eq24}) as 
\begin{equation}
    \gamma_{ij} \mapsto \gamma'_{ij} = \gamma_{ij} + \beta_i\partial_j \alpha + \beta_j\partial_i \alpha + \partial_i \alpha \partial_j \alpha,
\label{eq25}
\end{equation}
where $\beta_j(\bm{\lambda}) := -i(\phi(\bm{\lambda}), \partial_j \phi(\bm{\lambda})) \in \mathbb{R}$.
In addition, the term $\beta_j(\bm{\lambda})$ transforms as
\begin{equation}
    \beta_j \mapsto \beta'_j = \beta_j + \partial_j \alpha.
\label{eq26}
\end{equation}
Combining the above results, we are finally able to define a meaningful (i.e. gauge invariant) Riemannian metric on the state space as follows:
\begin{equation}
\begin{split}
    g_{ij}(\bm{\lambda}) &= \gamma_{ij}(\bm{\lambda}) - \beta_i(\bm{\lambda}) \beta_j(\bm{\lambda}) = \\
    &= \Re\big(h(\partial_i \phi(\bm{\lambda}), \partial_j \phi(\bm{\lambda}))\big) - h\big(\partial_i\phi(\bm{\lambda}),  \phi(\bm{\lambda}) \big) h\big(\phi(\bm{\lambda}), \partial_j \phi(\bm{\lambda})\big).
\label{eq27}
\end{split}
\end{equation}

\begin{proposition}
    \textit{Let the notation be as above. The metric $g_{ij}(\bm{\lambda})$ is gauge invariant (in the sense of Equation (\ref{eq24})).} 
    \end{proposition}

\begin{proof}
We apply Equation (\ref{eq25}) and Equation (\ref{eq26}) to Equation (\ref{eq27}).
\begin{equation*}
\begin{split}
    g'_{ij} &= \gamma'_{ij} - \beta'_i \beta'_j =\\
    &=\gamma_{ij} + \beta_i\partial_j \alpha + \beta_j\partial_i \alpha + \partial_i \alpha \partial_j \alpha - (\beta_i + \partial_i \alpha)(\beta_j + \partial_j \alpha) = \\
    &= \gamma_{ij} - \beta_i \beta_j = g_{ij}.
\end{split}
\end{equation*} 
\end{proof}
In terms of the metric \(g_{ij}\), the infinitesimal distance on \(\mathbb{P}(\mathcal{H})\) reads
\begin{equation*}
\begin{split}
    ds^2 &= g_{ij} d\lambda_i d\lambda_j = \\ 
    &= \Big( h(\partial_i \phi, \partial_j \phi) - h(\partial_i\phi(\bm{\lambda}),  \phi(\bm{\lambda}) ) h(\phi(\bm{\lambda}), \partial_j \phi(\bm{\lambda})\Big)d\lambda_i d\lambda_j.
\end{split}
\end{equation*}

\begin{observation}
    We observe that $\gamma_{ij}$ measures the distance between states in the unit sphere on the complex Hilbert space, while $g_{ij}$ measures the distance between rays in the projected Hilbert space $\mathbb{P}(\mathcal{H})$.
\end{observation}

The geometric structures introduced so far can be conveniently encoded into a single object, known as the {\sl quantum geometric tensor}.
For its definition, we go back the bra-ket notation as customary.  

\begin{definition}
Let the notation be as above and let $\ket{\phi(\bm{\lambda})}$ be a normalized state, i.e. $\braket{\phi(\bm{\lambda)} | \phi(\bm{\lambda)}}=1$.
The \textit{Quantum Geometric Tensor (QGT)} is defined as:
    \begin{equation}
    Q_{ij}(\bm{\lambda}) = \braket{\partial_i \phi (\bm{\lambda}) | \partial_j \phi(\bm{\lambda})} - \braket{\partial_i \phi (\bm{\lambda}) | \phi(\bm{\lambda})} \braket{ \phi (\bm{\lambda}) | \partial_j \phi(\bm{\lambda})}.
\end{equation}
\end{definition}

If we drop the request that $\braket{\phi(\bm{\lambda)} | \phi(\bm{\lambda)}}=1$, we define the \textit{Quantum Geometric Tensor} as
\begin{equation}
    Q_{ij}(\bm{\lambda}) = \frac{\braket{\partial_i \phi (\bm{\lambda}) | \partial_j \phi(\bm{\lambda})}}{\braket{\phi (\bm{\lambda})|\phi (\bm{\lambda})}} - \frac{\braket{\partial_i \phi (\bm{\lambda}) | \phi(\bm{\lambda})} \braket{ \phi (\bm{\lambda}) | \partial_j \phi(\bm{\lambda})}}{\braket{\phi (\bm{\lambda})|\phi (\bm{\lambda})}^2}.
\end{equation} \\

The previous quantities we defined and the QGT are related in the following way

\begin{equation}
    g_{ij} = \Re (Q_{ij}) \quad \text{and} \quad \sigma_{ij} = -\Im ( Q_{ij}).
\end{equation}

The real part of the QGT is called \textit{Quantum Metric Tensor (QMT)} and it is a Riemannian metric. It is closely related to quantum distinguishability measures, which quantify how distinguishable two quantum states are, namely, how well one can determine, through physical measurements, which of the two states has been prepared. 

\subsection{Fidelity and Quantum Geometric Tensor}

\hspace*{1.5em} In the previous section, we have introduced a
gauge invariant metric on the space of pure quantum
states, we now relate it to a direct measure of how distinguishable two states
are. For normalized pure states \(\lvert\phi\rangle\) and
\(\lvert\psi\rangle\), this measure is their {\sl fidelity} as detailed below.

\begin{definition}
Let $|\phi\rangle$ and $|\psi\rangle$ be two normalized pure quantum states. Their 
\textit{fidelity} is defined as
\begin{equation*}
    F(|\phi\rangle,|\psi\rangle)
    = |\langle\phi|\psi\rangle|^2
\end{equation*}
\end{definition}

The fidelity satisfies the following properties:
\begin{enumerate}[label = (\roman*)]
    \item \textit{bound}
    \[
    0 \leq F(|\phi\rangle,|\psi\rangle) \leq 1;
    \]

    \item \textit{symmetry}
    \[
    F(|\phi\rangle,|\psi\rangle)
    = F(|\psi\rangle,|\phi\rangle);
    \]

    \item \textit{identity of states}
    \[
    F(|\phi\rangle,|\psi\rangle)=1
    \iff
    |\psi\rangle=e^{i\alpha}|\phi\rangle,
    \qquad \alpha\in\mathbb{R};
    \]

    \item \textit{orthogonality}
    \[
    F(|\phi\rangle,|\psi\rangle)=0
    \iff
    \langle\phi|\psi\rangle=0;
    \]

    \item \textit{invariance under unitary transformations}
    \[
    F(U|\phi\rangle,U|\psi\rangle)
    =F(|\phi\rangle,|\psi\rangle),
    \]
    where $U$ is a unitary operator.
\end{enumerate}

The fidelity quantifies the degree of overlap between the two states, ranging from $0$ (orthogonal states) to $1$ (identical states).

The connection between fidelity and the QMT becomes particularly clear when considering two infinitesimally close quantum states. Let $|\phi(\boldsymbol{\lambda})\rangle$ be a normalized pure state. The fidelity between this state and a nearby state $|\phi(\boldsymbol{\lambda}+d\boldsymbol{\lambda})\rangle$ can be expanded as
\begin{equation*}
    F(\boldsymbol{\lambda},\boldsymbol{\lambda}+d\boldsymbol{\lambda})
    = 1-g_{ij}(\boldsymbol{\lambda})\,d\lambda^i d\lambda^j
    + O(||d\boldsymbol{\lambda}||^3),
\end{equation*}
where $g_{ij}$ is the quantum metric tensor, given by the real part of the quantum geometric tensor. Thus, the infinitesimal loss of fidelity between neighboring states is determined by the quantum metric tensor, which provides a geometric measure of their distinguishability. In this sense, the quantum metric tensor quantifies how rapidly a quantum state changes under variations of its parameters. \\

\subsection{Berry Curvature}
\hspace*{1.5em} The imaginary part of the quantum geometric tensor is related to the Berry curvature, which, when non-degenerate, defines a symplectic form associated with quantum geometry. In particular, the quantum geometric tensor can be decomposed as
\[
Q_{ij}=g_{ij}-\frac{i}{2}\mathcal{F}_{ij},
\]
where \(\mathcal{F}_{ij}\) is called the \textit{Berry curvature}. 
As a $2$-form it reads 
\begin{equation*}
    \mathcal{F}
    =\frac{1}{2}\mathcal{F}_{ij}
    \,d\lambda^i\wedge d\lambda^j.
\end{equation*}

It is related to the QGT's imaginary part through
\[
\mathcal{F}_{ij}=-2\,\Im(\,Q_{ij}).
\]
The Berry curvature is an antisymmetric tensor and can be regarded as the curvature associated with the \textit{Berry connection}, defined as
\[
\mathcal{A}_{i}(\boldsymbol{\lambda})
=i\langle\phi(\boldsymbol{\lambda})|
\partial_{i}\phi(\boldsymbol{\lambda})\rangle.
\]
The corresponding Berry curvature is given by
\[
\mathcal{F}_{ij}
=\partial_{i}\mathcal{A}_{j}
-\partial_{j}\mathcal{A}_{i}.
\]

The Berry connection describes how the phase of a quantum state changes as the parameters of the system vary. Given a closed path \(C\) in the parameter space, the integral of the Berry connection along this path defines the \textit{Berry phase}:
\[
\gamma_B(C)=\oint_C
\mathcal{A}_{i}(\boldsymbol{\lambda})\,d\lambda^i.
\]
By applying Stokes' theorem, this line integral can be expressed as a surface integral of the Berry curvature over any surface \(S\) bounded by \(C\):
\[
\gamma_B(C)
=\int_S d\mathcal{A}
=\frac{1}{2}\int_S
\mathcal{F}_{ij}\,d\lambda^i\wedge d\lambda^j.
\]
Equivalently, in differential-form notation, one can write
\[
\gamma_B(C)=\int_S\mathcal{F},
\]
where \(\mathcal{F}=d\mathcal{A}\) is the Berry curvature $2$-form
and the Berry connection is defined smoothly on the surface \(S\).

The Berry phase is an additional phase acquired by a quantum state when a parameter of the system is varied slowly, or adiabatically, along a closed path in parameter space. It can be regarded as a kind of geometric memory of the path followed by the state: it depends on the geometry of the path rather than on the particular point at which the evolution starts or ends.

While the global phase of an individual quantum state has no physical significance, relative phases can have observable consequences. For instance, if two identical copies of a quantum system are transported adiabatically along different paths in parameter space and subsequently recombined, the resulting interference pattern depends on the phase difference accumulated along the two paths, which may include a contribution from the corresponding Berry phases. \\

\subsection{ QGT and Quantum Fisher Information}
\hspace*{1.5em} Now, let us give an important example of QGT allowing us
a direct comparison with the Quantum Fisher Information matrix.
Assume that $\ket{\phi(\lambda)} \in \mathbb P\mathcal{(H)}$ and that it depends smoothly
only on the single parameter $\lambda$ such that $ \ket{d \phi (\lambda)} = d \lambda \frac{d \ket{\phi(\lambda)}}{d \lambda}$. 

We rewrite the QGT as

\begin{equation}
    Q
    (\lambda) = \frac{d \bra{\phi(\lambda)}}{d \lambda} \frac{d \ket{\phi(\lambda)}}{d \lambda} - \left| \frac{d \bra{\phi(\lambda)}}{d \lambda} \ket{\phi(\lambda)} \right|^2.
\label{qgt_single}
\end{equation}
where no indices appear, since it is a $1\times 1$ matrix.
Then, we can compare Equation (\ref{qgt_single}) with the expression of the quantum Fisher information matrix for pure states in Equation (\ref{fisher_quant_single}) obtaining 
\begin{equation}
    Q(\lambda) = \frac{1}{4} F_Q.
\end{equation}
This quantity is real and nonnegative. 
We can conclude that, in the case of pure states and single parameter dependence, the quantum geometric tensor and quantum Fisher information are proportional, so the quantum Fisher information matrix gives us information about the distinguishability of quantum pure states. 
For a model depending on several parameters, one can check that the quantum Fisher
information matrix satisfies
\[
(F_Q)_{ij}=4\,\operatorname{Re}Q_{ij}=4g_{ij}.
\]

\subsection{Example: Spin $1/2$ in a Magnetic Field}

\hspace*{1.5em} A particularly simple example of the quantum geometric tensor is provided by a spin-\(1/2\) particle subjected to an external magnetic field whose direction varies slowly in time. This system is especially useful because its Hamiltonian and eigenstates can be obtained analytically, allowing us to calculate explicitly both the real and imaginary parts of the QGT.

We consider the Zeeman Hamiltonian
\[
H=-\boldsymbol{\mu}\cdot\mathbf{B}
=-\frac{\gamma\hbar}{2}\mathbf{B}\cdot\boldsymbol{\sigma},
\]
where \(\gamma>0\) is the gyromagnetic ratio, \(\boldsymbol{\sigma}=(\sigma_x,\sigma_y,\sigma_z)\) is the vector of Pauli matrices, and \(\mathbf{B}\) is the external magnetic field. We assume that the magnitude of the magnetic field remains constant, while its direction is allowed to vary. Introducing spherical coordinates, the magnetic field can be written as
\[
\mathbf{B}
=B
\begin{pmatrix}
\sin\theta\cos\varphi\\
\sin\theta\sin\varphi\\
\cos\theta
\end{pmatrix},
\]
where \(B=|\mathbf B|\), \(\theta\) is the polar angle and \(\varphi\) is the azimuthal angle.

Using the Pauli matrices
\[
\sigma_x=
\begin{pmatrix}
0&1\\
1&0
\end{pmatrix},
\qquad
\sigma_y=
\begin{pmatrix}
0&-i\\
i&0
\end{pmatrix},
\qquad
\sigma_z=
\begin{pmatrix}
1&0\\
0&-1
\end{pmatrix},
\]
the Hamiltonian takes the explicit form
\[
H(\theta,\varphi)
=-\frac{\hbar\gamma B}{2}
\begin{pmatrix}
\cos\theta & \sin\theta\,e^{-i\varphi}\\
\sin\theta\,e^{i\varphi} & -\cos\theta
\end{pmatrix}.
\]

The eigenvalues of this Hamiltonian are
\[
E_{\pm}=\pm\frac{\hbar\gamma B}{2}.
\]
In particular, the ground-state energy is
\[
E_0=-\frac{\hbar\gamma B}{2},
\]
and the corresponding normalized eigenstate is
\[
|\phi_0(\theta,\varphi)\rangle
=
\begin{pmatrix}
\cos\frac{\theta}{2}\\[2mm]
e^{i\varphi}\sin\frac{\theta}{2}
\end{pmatrix}.
\]
This state describes a spin aligned with the direction of the magnetic field.

The evolution is said to be adiabatic when the magnetic field rotates sufficiently slowly so that the spin remains aligned with it throughout the evolution. In this case, if the system is initially prepared in its ground state, it remains in the instantaneous ground state throughout the evolution, up to an overall phase (dynamical and geometric phases).

We can now calculate the quantum geometric tensor associated with the ground state. Using its definition,
\[
Q_{ij}
=
\langle\partial_i\phi_0|
\left(\mathbb{I}-|\phi_0\rangle\langle\phi_0|\right)
|\partial_j\phi_0\rangle,
\]
where \(i,j\in\{\theta,\varphi\}\), we obtain
\[
Q_{ij}
=
\begin{pmatrix}
Q_{\theta\theta}&Q_{\theta\varphi}\\
Q_{\varphi\theta}&Q_{\varphi\varphi}
\end{pmatrix}
=
\frac{1}{4}
\begin{pmatrix}
1&i\sin\theta\\
-i\sin\theta&\sin^2\theta
\end{pmatrix}.
\]

The quantum geometric tensor can be decomposed into its real and imaginary parts, as we did before
\[
Q_{ij}
=g_{ij}-\frac{i}{2}\mathcal F_{ij}.
\]

The real part gives
\[
g_{ij}
=
\frac{1}{4}
\begin{pmatrix}
1&0\\
0&\sin^2\theta
\end{pmatrix}.
\]
Consequently, the infinitesimal distance between two neighbouring quantum states is
\[
ds^2
=g_{ij}\,d\lambda^i d\lambda^j
=\frac{1}{4}
\left(d\theta^2+\sin^2\theta\,d\varphi^2\right).
\]
This is precisely the metric of a sphere of radius \(1/2\). Therefore, the quantum metric describes the geometry of the space of ground states as the direction of the magnetic field varies. In particular, it quantifies how distinguishable two infinitesimally close ground states are: the larger their distance according to this metric, the more rapidly the corresponding quantum states change under variations of the parameters.

On the other hand, the imaginary part of the QGT is
\[
\Im(Q_{ij})
=
\frac{1}{4}
\begin{pmatrix}
0&\sin\theta\\
-\sin\theta&0
\end{pmatrix}.
\]
It determines the Berry curvature through
\[
\mathcal F_{ij}
=-2\Im(Q_{ij}),
\]
which gives
\[
\mathcal F_{\theta\varphi}
=-\frac{1}{2}\sin\theta,
\qquad
\mathcal F_{\varphi\theta}
=\frac{1}{2}\sin\theta.
\]
Equivalently, the Berry curvature $2$-form reads
\[
\mathcal F
=-\frac{1}{2}\sin\theta\,
d\theta\wedge d\varphi.
\]

Its physical meaning becomes clear by considering the Berry phase acquired when the direction of the magnetic field is varied adiabatically along a closed path in parameter space. The Berry curvature determines this phase through its surface integral,
\[
\gamma_B(C)
=\int_S\mathcal F
=-\frac{1}{2}\Omega(S) \quad (\text{mod } 2\pi),
\]
where \(\Omega(S)\) is the oriented solid angle subtended by the surface enclosed by the path on the unit sphere.

\subsection{Quantum Geometric Tensor and Kähler Geometry}
\hspace*{1.5em} In this section we want to study in detail the relationship between the quantum geometric tensor and Kähler geometry. In fact, we will verify that the QGT has the same form of Equation (\ref{eq36}). For more details, see \cite{hou}.

Let us start by considering a vector $\ket{\phi'} \in \mathbb{C}^n$, such that $\braket{\phi' | \phi'} \neq 1$ in general. Its QGT can be written, as we saw before, as 

\begin{equation}
    Q_{ij} = \frac{\braket{\partial_i \phi' | \partial_j \phi'}}{\braket{\phi' |\phi' }} - \frac{\braket{\partial_i \phi'  | \phi} \braket{ \phi'  | \partial_j \phi'}}{\braket{\phi' |\phi' }^2}.
\label{eq37}
\end{equation}

\begin{proposition}
    \textit{Let $Q_{ij}$ be the quantum geometric tensor as in Equation (\ref{eq37}) and $ds^2$ the Fubini-Study metric as in Equation (\ref{eq36}). Then, $Q_{ij}$ and $ds^2$ are equivalent.}
\end{proposition}

\begin{proof}

In complex coordinates, $\ket{\phi'} = (z^0, z^1,\ldots, z^{n-1})^T$, $z_i \in \mathbb{C}$ and $\braket{\phi' | \phi'}$ becomes

\begin{equation*}
\begin{split}
    r^2 &:= \braket{\phi' | \phi'} = \braket{(z^0, z^1,\ldots, z^{n-1})^T | (z^0, z^1,\ldots, z^{n-1})^T} =\\
    &= \delta_{\alpha \beta} \overline{z}^\alpha z^\beta = \overline{z}^\alpha z_\alpha,
\end{split}
\end{equation*}

where $\alpha, \beta = 0,1,\ldots,n-1$ and $\overline{z}^i$ is the complex conjugate of $z^i$. 

Now, we want to build a coordinate system for $\ket{\phi} \in  \mathbb{C}\mathbb{P}^{n-1}$ starting from the coordinates of $\ket{\phi'} \in \mathbb{C}^n$. This can be done by supposing $z^0 \neq 0$ and by defining $w^j = \frac{z^j}{z^0}$ as in Equation (\ref{eq33}), where $j = 1,2,\ldots,n-1$.  

We observe that  

\begin{equation*}
    \partial_j := \frac{\partial}{\partial w^j} = z^0 \frac{\partial}{\partial z^j}
\end{equation*}

and because of that we have

\begin{equation*}
    \ket{\partial_j \phi'} = z^0(0,\ldots,1,\ldots,0)^T,
\end{equation*}

where the $1$ is in the $j$-th position.

Using the previous expressions, we can rewrite all the terms that we find in Equation (\ref{eq37}) with respect to the homogeneous coordinates

\begin{equation}
\begin{split}
    \braket{\partial_i \phi' | \partial_j \phi'} &= \braket{z^0(0,\ldots,1,\ldots,0)^T | z^0(0,\ldots,1,\ldots,0)^T} = \delta_{ij} \overline{z}^0 z^0, \\
    \\
    \braket{\partial_i \phi' | \phi'} &= \braket{z^0(0,\ldots,1,\ldots,0)^T | (z^0, z^1,\ldots, z^{n-1})^T} = \overline{z}^0 z^i, \\
    \\
    \braket{\phi' | \partial_j \phi'} &= \braket{(z^0, z^1,\ldots, z^{n-1})^T | z^0(0,\ldots,1,\ldots,0)^T } = \overline{z}^j z^0.
\label{eq38}
\end{split}
\end{equation}

It is now possible to substitute Equation (\ref{eq38}) in Equation (\ref{eq37}) obtaining 

\begin{equation}
    Q_{ij} = \frac{\delta_{ij}\overline{z}^0 z^0}{\overline{z}^\alpha z_\alpha} - \frac{\overline{z}^0 z^i \overline{z}^j z^0}{(\overline{z}^\alpha z_\alpha)^2}.
\label{eq39}
\end{equation}

This expression can be simplified by writing it in terms of the inhomogeneous coordinates $w^j$. 

Let us start to work on the denominator of the first term of Equation (\ref{eq39})

\begin{equation*}
\begin{split}
    \overline{z}^\alpha z_\alpha &= \overline{z}^0 z^0 + \overline{z}^1 z^1 + \ldots + \overline{z}^{n-1} z^{n-1} = \\
    =& \left( 1 + \frac{\overline{z}^1 z^1}{\overline{z}^0 z^0} + \ldots + \frac{\overline{z}^{n-1} z^{n-1}}{\overline{z}^0 z^0} \right) \overline{z}^0 z^0 = \\
    &= (1 + \overline{w}^1 w^1 + \ldots + \overline{w}^{n-1} w^{n-1}) \overline{z}^0 z^0 \\
    &= (1 + \overline{w}^k w_k)\overline{z}^0 z^0.
\end{split}
\end{equation*}

Now we can substitute directly in Equation (\ref{eq37})

\begin{equation*}
\begin{split}
    Q_{ij} &= \frac{\delta_{ij}\overline{z}^0 z^0}{(1 + \overline{w}^k w_k)\overline{z}^0 z^0} - \frac{\overline{z}^0 z^i \overline{z}^j z^0}{(1 + \overline{w}^k w_k)^2 (\overline{z}^0 z^0)^2} = \\
    &= \frac{\delta_{ij}}{(1 + \overline{w}^k w_k)} - \frac{\frac{z^i \overline{z}^j}{\overline{z}^0 z^0} (\overline{z}^0 z^0)^2}{(1 + \overline{w}^k w_k)^2 (\overline{z}^0 z^0)^2} = \\
    &= \frac{\delta_{ij}}{(1 + \overline{w}^k w_k)} - \frac{w^i\overline{w}^j}{(1 + \overline{w}^k w_k)^2}.
\end{split}
\end{equation*}

The final expression reads 

\begin{equation}
    Q_{ij} = \frac{(1 + \overline{w}^k w_k)\delta_{ij} - w^i\overline{w}^j}{(1 + \overline{w}^k w_k)^2}.
\end{equation}

We conclude by writing the metric as

\begin{equation}
    ds^2 = Q_{ij}d\overline{w}_i dw^j  = \frac{(1 + \overline{w}^k w_k)\delta_{ij} - w^i\overline{w}_j}{(1 + \overline{w}^k w_k)^2} d\overline{w}_i dw^j.
\end{equation} 
\end{proof}

We observe that, when considering a single parameter, the QGT reduces to a real quantity and coincides with the corresponding component of the quantum metric tensor. More generally, the real part of the QGT defines the quantum metric tensor, which, in the case of pure states, coincides precisely with the Fubini–Study metric introduced in Equation (\ref{eq36}). The latter is the natural Riemannian metric on the complex projective space and, together with the Berry curvature arising from the imaginary part of the QGT, gives rise to its Kähler structure.

\appendix

\section{Quantum-Mechanical Formalism}
\label{app:quantum-mechanics}

{

\hspace*{1.5em} This appendix recalls the basic quantum-mechanical notions used in the
paper. For a complete introduction, see \cite{nielsen, ercolessi}. We describe states,
their evolution, and measurements; this is not intended as a complete
axiomatization of quantum mechanics.

\subsection{Postulates of Quantum Mechanics}
Quantum mechanics is built upon a set of fundamental postulates that define its mathematical framework and specify how physical states, observables, and measurement processes are represented within the theory. Let us state them.

\medskip
\textit{Postulate 1}: Associated to any isolated physical system is a complex vector space with inner product, i.e. a Hilbert space $\mathcal{H}$, known as the \textit{state space} of the system. The system is completely described by its state vector $\ket\phi$, which is a unit vector in the system's state space. \\ 

\textit{Postulate 2}: The evolution of a closed quantum system is described by a unitary operator $U$ such that $\ket{\phi}\mapsto U\ket\phi$. If $H$ is the Hamiltonian of the system and $\Delta t$ the evolution time interval, $U$ can be written as 
\[
U(\Delta t)=e^{-iH\Delta t/\hbar}.
\]
In natural units, $\hbar=1$. 

\textit{Postulate 3}: quantum measurements are described by a collection $\{M_\mu\}_\mu$ of measurements operators that acts on the state space. 
The index $\mu$ refers to the measurement outcomes.
The measurement on a system in the state $\ket{\phi}$ is:
    \begin{enumerate}[label = (\roman*)]
        \item \textit{probabilistic}, with the possible outcomes given by 
        \begin{equation*}
            \mu \quad \text{with probability } p_\mu = \bra{\phi} M_\mu^\dagger M_\mu \ket{\phi};
        \end{equation*}
        \item \textit{destructive}, after the measurement with outcome $\mu$ the state of the system has collapsed into the new state 
    \begin{equation}\label{pure-st}
            \ket{\phi'} = \frac{M_\mu \ket{\phi}}{\sqrt{\bra{\phi} M_\mu^\dagger M_\mu \ket{\phi}}}.
        \end{equation}
    \end{enumerate}
    The measurements operators satisfies the completeness condition 
    \begin{equation*}
        \sum_\mu M^\dagger_\mu M_\mu=\mathbb{I}  
    \end{equation*}
    which expresses the fact that probabilities sum to one
    \begin{equation*}
        1 = \sum_\mu p_\mu = \sum_\mu\bra{\phi} M_\mu^\dagger M_\mu \ket{\phi}
    \end{equation*}
    Note that quantum measurements differ from classical ones in the way measurement outcomes are obtained and described. In classical physics, a measurement reveals a property of the system, while in quantum mechanics the outcome is generally probabilistic and depends on the state of the system. Moreover, the measurement can affect the state itself. \\

\subsection{Pure states}    
    Following the postulates of quantum mechanics, we now turn to the mathematical representation of pure quantum states, focusing on the distinction between state vectors and the physical states they represent.

A \textit{pure state} is represented by a normalized vector \(\ket{\phi}\in\mathcal H\), satisfying \(\braket{\phi|\phi}=1\). However, the physical state is not uniquely associated with a particular vector, but rather with a ray:
\[
[\phi]=\{c\ket{\phi}:c\in\mathbb C,\ c\neq 0\}.
\]
In particular, any two normalized vectors that differ by a global phase, such as \(\ket{\phi}\) and \(e^{i\alpha}\ket{\phi}\), physically represent the same pure state.

This equivalence is reflected in the transition probabilities between pure states, which are given by the squared modulus of their inner product. Since these probabilities are invariant under independent global phase transformations of either state vector, vectors differing only by a global phase yield identical transition probabilities with respect to any other state. They are therefore physically indistinguishable and represent the same quantum state. \\
Thus, the set of pure states is the projective Hilbert space $\mathbb P(\mathcal H)$. We often use a normalized vector as a representative of its ray. \\
If two systems have Hilbert spaces $\mathcal H_A$ and $\mathcal H_B$,
the joint system has Hilbert space
$\mathcal H_A\otimes\mathcal H_B$. A joint pure state need not be a
product of states of the two systems; such states are called \textit{entangled}.
    }

\section{Complex Differential Geometry}
\label{app:cmplx}
\hspace*{1.5em} In this section, we will introduce some basic concepts of complex differential geometry, to keep this work self-contained.
For more details, see \cite{ben, huy, nakahara}. 

\subsection{Basic Definitions}
\hspace*{1.5em} Let us start with some important definitions. 

\begin{definition}
    A \textit{holomorphic atlas} on a differentiable manifold $M$ of (real) dimension $2n$ 
    is an atlas $\{(U_i, \phi_i:U_i \longrightarrow \mathbb C^n)\}_{j \in J}$, 
    where $\phi_i$ are homeomorphisms onto their images open in $\mathbb{C}^n$, and such that the transition functions 
        \begin{equation*}
            \phi_i \circ \phi_j^{-1} \, : \, \phi_j(U_i \cap U_j) \rightarrow \phi_i(U_i \cap U_j)
        \end{equation*}
        are holomorphic. 
        
        In addition, two holomorphic atlases $(U_i, \phi_i)$, $(V_i, \psi_i)$, with a non-trivial intersection $U \cap V \neq  \emptyset$, are said to be \textit{equivalent} if all their charts are \textit{compatible}, i.e. if the functions

        \begin{equation*}
            \phi_i \circ \psi_j^{-1} \, : \, \psi_j(U_i \cap V_j) \rightarrow \phi_i(U_i \cap V_j)
        \end{equation*}
        are holomorphic. 
\end{definition}

A holomorphic atlas is called \textit{maximal} if it is not a subset of any other atlas.

Now, we are ready to give the definition of complex manifold which, in simple terms, is a topological space with holomorphic transition functions and that locally looks like $\mathbb{C}^n$.   

\begin{definition}
    A differentiable manifold $M$ of real dimension $2n$ is a \textit{complex manifold} of dimension $n$
    if it is an Hausdorff topological space together with a maximal holomorphic atlas. 
\end{definition} 

\begin{definition}
    Let $M$ be a complex manifold and $p \in M$. Then, an \textit{almost complex structure} is a map $J:TM\longrightarrow TM$, $J^2=-1$
which in local coordinates reads
    \begin{equation*}
        J_p \, : \, T_pM \rightarrow T_pM, \qquad
        J_p \left( \frac{\partial}{\partial x^j} \right) = \frac{\partial}{\partial y^j}, \, \, \, \, \, \, J_p \left( \frac{\partial}{\partial y^j} \right) = - \frac{\partial}{\partial x^j}.
    \end{equation*}
where $T_pM$ is the tangent space on $M$ at $p$.
\end{definition}

Note that for a complex number $z^j = x^j + iy^j$ the almost complex structure behaves as follows 

\begin{equation*}
    J_p \left( \frac{\partial}{\partial z^j} \right) = i\frac{\partial}{\partial z^j}, \, \, \, \, \, \, J_p \left( \frac{\partial}{\partial \overline{z}^j} \right) = - i \frac{\partial}{\partial \overline{z} ^j}.
\end{equation*}

We want to build the notion of Hermitian manifold.

\begin{definition}
Let $M$ be a Riemannian manifold with an almost complex structure. The Riemannian metric $g$ on $M$ is an \textit{Hermitian structure} 
on $M$ if for any point $p \in M$ the scalar product $g_p$ on $T_pM$ is compatible with the almost complex structure $J_p$, i.e. 
    \begin{equation*}
        g_p(J_p X, J_p Y) = g_p (X,Y),
    \end{equation*}
    where $X,Y \in T_pM$. 
    We call such $M$ an \textit{(almost) Hermitian manifold}.  
\end{definition}

\begin{theorem}
    \textit{Any complex manifold admits a Hermitian structure. }
\label{theo}
\end{theorem} 

For the proof of Theorem \ref{theo}, see \cite{huy}. 

\subsection{Kähler manifolds}
\hspace*{1.5em} In this section we will focus on a particular case of complex manifolds called Kähler manifolds. 
We start by associating to a manifold a tensor field $\omega$ called the {\sl fundamental form}. 

\begin{definition}
    Let the notation be as above.
   A \textit{fundamental form} $\omega$ is a tensor field associated to a Hermitian structure on $M$ given by:
    \begin{equation*}
        \omega_p(X,Y)=g_p(J_pX,Y)
    \end{equation*}
    such that 
    \begin{equation*}
        \begin{split}
            \omega_p(X,Y) &= g_p(J_pX,Y)=g_p(J_p^2X,J_pY) = -g_p(JY,X) = -  \omega_p(Y,X) \\
            \omega_p(J_pX,J_pY) &= g_p(J_p^2X,J_pY) = g_p(J_p^3X,J^2_pY) = \omega_p(X,Y).
        \end{split}
    \end{equation*}
A Hermitian structure on a complex manifold is \textit{Kähler} if its fundamental form is closed,
i.e. $d\omega=0$ ($d = \partial + \overline{\partial}$). In this case, we call $\omega$ \textit{Kähler form}. 
\end{definition}

\begin{definition}
A complex manifold $M$ endowed with a Kähler structure is called \textit{Kähler manifold}. 
\end{definition}

\begin{theorem}
    \textit{On a  Kähler manifold $M$ the following structures are compatible with each other:}

    \begin{enumerate}[label = (\roman*)]
        \item \textit{an almost complex structure $J$;}
        \item \textit{a closed fundamental form $\omega$;}
        \item \textit{a Riemannian metric $g$;}
        \item \textit{a Hermitian metric, i.e. a Hermitian product $h$ on $TM$ such that $h=g-i\omega$.}
    \end{enumerate}
\end{theorem}


\subsection{The complex projective space}
\hspace*{1.5em} A very important example of Kähler manifold is the complex projective space and we are going to study it in more detail. 
We recall first the definition of complex projective space. 

    \begin{definition}
        Let $V \simeq \mathbb{C}^n$ be a complex vector space, the associated \textit{complex projective space} is 
        \begin{equation*}
            \mathbb{C}\mathbb{P}^{n-1} = (\mathbb{C}^n \setminus \{0\} / \sim),
        \end{equation*}
        where $\sim$ is defined by 
        \begin{equation*}
            (x_0,x_1,\ldots,x_{n-1}) \sim (y_0,y_1,\ldots,y_{n-1}) \iff (x_0,x_1,\ldots,x_{n-1})=\lambda(y_0,y_1,\ldots,y_{n-1})
        \end{equation*}
        $\lambda \in \mathbb{C}\setminus \{0\}$.
    \end{definition}

We will now delineate the most important steps in order to derive a metric on $\mathbb{C}\mathbb{P}^{n-1}$. 

Let $z=(z_0,\ldots,z_{n-1}) \in \mathbb{C}^n$ be the \textit{homogeneous coordinates} on the complex space, we define the \textit{inhomogeneous coordinates} on the complex projective space as 

\begin{equation}
    w^j = \frac{z^j}{z^0}, \, \, \, \, \, w^j \in \mathbb{C}^{n-1},
\label{eq33}
\end{equation}
for $j=1,\ldots,n-1$, $z^0 \neq 0$. 

On the chart \(z^0\neq 0\), with inhomogeneous coordinates
\(w^j=z^j/z^0\), \(j=1,\ldots,n-1\), define the local
Fubini--Study Kähler potential by
\[
K_0(w,\overline{w})
=
\log\left(1+\sum_{k=1}^{n-1}|w^k|^2\right).
\]
The associated fundamental form is
\begin{equation}\label{eq34}
\begin{aligned}
\omega_{\mathrm{FS}}
&= i\,\partial\overline{\partial}K_0\\
&= i\sum_{i,j=1}^{n-1}
\frac{\partial^2 K_0}
     {\partial w^i\,\partial\overline{w^j}}\,
dw^i\wedge d\overline{w^j}\\
&= i\sum_{i,j=1}^{n-1}
\frac{
\left(1+\sum_{k=1}^{n-1}|w^k|^2\right)\delta_{ij}
-\overline{w^i}w^j
}{
\left(1+\sum_{k=1}^{n-1}|w^k|^2\right)^2
}\,
dw^i\wedge d\overline{w^j}.
\end{aligned}
\end{equation}
Since \(\omega_{\mathrm{FS}}=i\,\partial\overline{\partial}K_0\),
it is closed, and hence is a Kähler form 
on $\mathbb{C}\mathbb{P}^{n-1}$.





\begin{proposition}
    \textit{Let the notation be as above. Then, a fundamental form $\omega$ can be written as}

    \begin{equation}
    \omega = i g_{i \overline{j}} dw^i \wedge d \overline{w}^j,
\label{eq35}
\end{equation}

\textit{where $g_{i \overline{j}} = \left( \frac{\partial}{\partial w^i}, \frac{\partial}{\partial \overline{w}^j} \right)$ is the $ij$-element of the Hermitian metric $g$ with respect to the inhomogeneous coordinates on the tangent space.}
\end{proposition}

In our example, comparing  Equation (\ref{eq34}) and Equation (\ref{eq35}) we have that $ g_{i \overline{j}}$ is

\begin{equation*}
    g_{i \overline{j}} = \frac{\delta_{ij} (\sum_k w^k \overline{w}^k + 1 ) - w^i \overline{w}^j}{(\sum_k w^k \overline{w}^k + 1 )^2}.
\end{equation*}

So, finally we can conclude that the metric we were looking for is

\begin{equation}
    ds^2 = g_{i \overline{j}} d w^i d \overline{w}^j = \frac{\delta_{ij} ( w_k \overline{w}^k + 1 ) - w_i \overline{w}^j}{ (w_k \overline{w}^k + 1 )^2} d w_j d \overline{w}^i
\label{eq36}
\end{equation}

and we call it the \textit{Fubini-Study metric}. It can actually be proven that it satisfies all the properties of a metric, for more details about that see \cite{huy}.

\end{document}